%% file: main.tex
\documentclass[conference]{IEEEtran}
\IEEEoverridecommandlockouts
\usepackage{cite}
\usepackage{amsmath,amssymb,amsfonts}
\usepackage{algorithmic}
\usepackage{graphicx}
\usepackage{textcomp}
\usepackage{xcolor}
\usepackage{booktabs}
\usepackage{multirow}
\usepackage{url}
\usepackage{tikz}
\usetikzlibrary{shapes.geometric, arrows.meta, positioning, fit, backgrounds, calc}
\def\BibTeX{{\rm B\kern-.05em{\sc i\kern-.025em b}\kern-.08em
    T\kern-.1667em\lower.7ex\hbox{E}\kern-.125emX}}
\begin{document}

\title{OrcheQ: A Multi-Agent Orchestrated System for Quantum Circuit Code Generation, Optimization, and Verification \thanks{This manuscript has been authored by UT-Battelle, LLC, under Contract No. DE-AC05-00OR22725 with the U.S. Department of Energy. The United States Government
retains and the publisher, by accepting the article for publication, acknowledges that
the United States Government retains a non-exclusive, paid-up, irrevocable, worldwide license to publish or reproduce the published form of this manuscript, or allow
others to do so, for the United States Government purposes. The Department of
Energy will provide public access to these results of federally sponsored research in
accordance with the DOE Public Access Plan.}}

\author{
\IEEEauthorblockN{Sharmin Afrose\textsuperscript{\dag}, Nicholas Stapleton\textsuperscript{*}, Ethan Seefried\textsuperscript{\dag}, Vicente Leyton Ortega\textsuperscript{\S}, Travis S. Humble\textsuperscript{\P}, Tirthankar Ghosal\textsuperscript{\dag}}
\IEEEauthorblockA{\textsuperscript{\dag}Computer Science and Mathematics Division, Oak Ridge National Laboratory, Oak Ridge, Tennessee\\
\textsuperscript{*}The Bredesen Center for Interdisciplinary Research \& Education, University of Tennessee, Knoxville, Tennessee\\
\textsuperscript{\S}Computational Sciences and Engineering Division, Oak Ridge National Laboratory, Oak Ridge, Tennessee\\
\textsuperscript{\P}Quantum Science Center, Oak Ridge National Laboratory, Oak Ridge, Tennessee\\
\{afroses, seefriedej, leytonorteva, humblets, ghosalt\}@ornl.gov, nstaple3@vols.utk.edu}
}

\maketitle

\begin{abstract}
Large language models (LLMs) can write quantum programs, but existing systems usually handle a single subtask, such as generation or optimization, in a single programming framework, and few of them check their own output. We present OrcheQ, an eight-agent system built on CrewAI that takes a natural-language request through code generation, gate optimization, quantum error correction (QEC) analysis, verification, and simulation. A semantic router classifies the request, retrieval-augmented generation (RAG) draws on three domain-specific vector stores, and a four-layer verifier combines semantic similarity, syntax validation, intent keywords, and a critique from a second LLM. OrcheQ generates code for nine quantum programming frameworks and runs it on ten simulator backends exposed through a Model Context Protocol (MCP) server; runtime errors are returned to the generator for regeneration. On the 151-task Qiskit HumanEval benchmark, OrcheQ solves 64.2\% of tasks on its first pass and 71.5\% after re-running 11 stochastic failures, compared with 66.2\% for zero-shot Claude Opus 4.6 and 56.3\% for the best fine-tuned open model. On a new 70-circuit benchmark, the cross-LLM verifier reaches an F1 score of 0.70, the optimizer preserves the output distribution of 39 of 40 circuits, every one of the ten backends runs its framework-coverage circuit, and the QEC agent scores 5/5 on all ten error-correction cases.
\end{abstract}


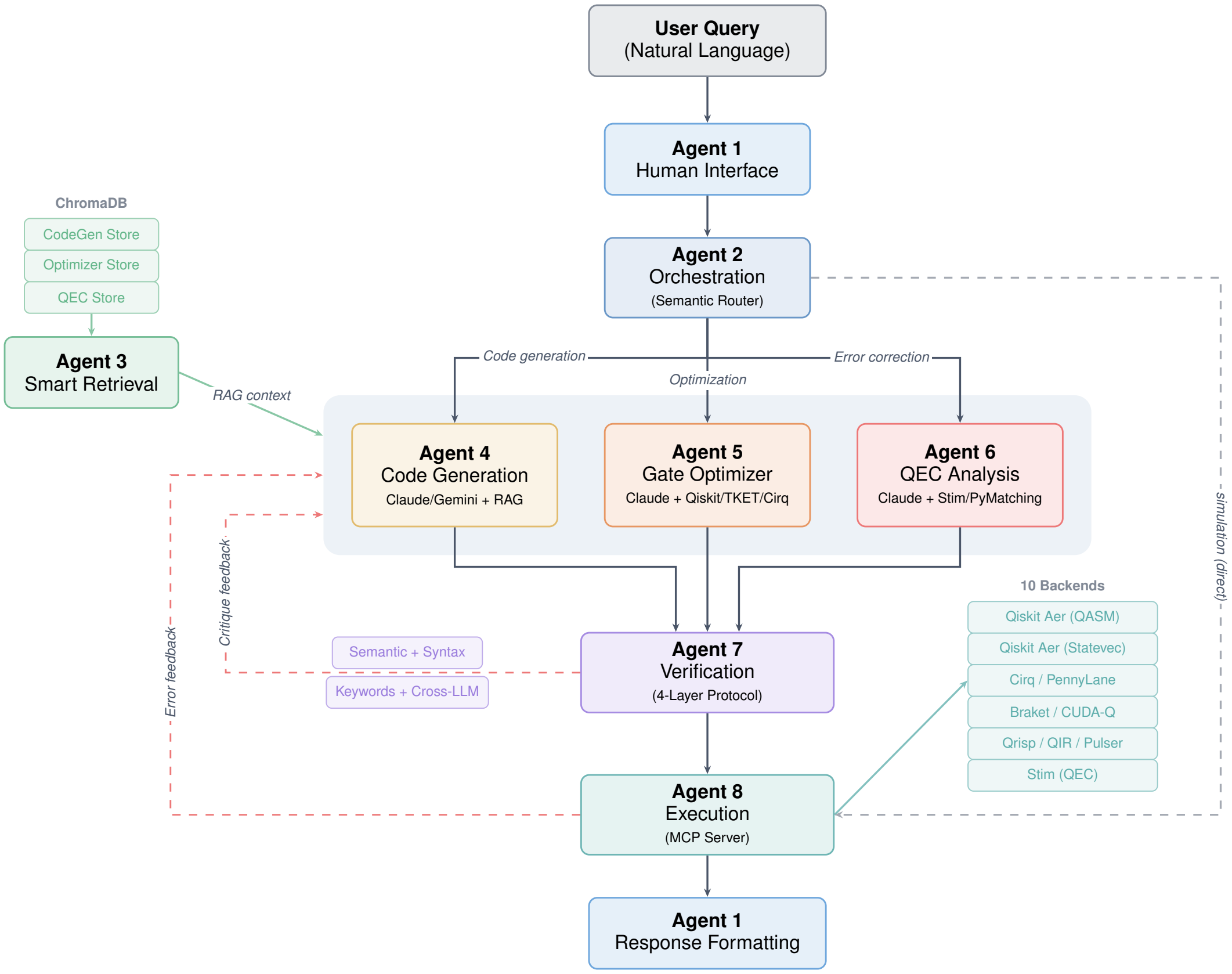
\begin{figure*}[!t]
\centering\resizebox{0.85\textwidth}{!}{\input{fig1_tikz}}
\caption{OrcheQ system architecture. The Human Interface Agent clarifies the query, the Orchestration Agent routes it to one of four intents, the Smart Retrieval Agent queries domain-specific vector stores, a specialist agent produces the output, the Verification Agent scores it with four layers, and the Execution Agent runs the circuit on one of ten simulator backends, with an optional feedback loop to the specialist.}
\label{fig:architecture}
\end{figure*}

\section{Introduction}

Quantum computers now exceed one thousand physical qubits \cite{aicqc2025nature}, yet programming them remains difficult. Quantum software development kits (SDKs) such as Qiskit, PennyLane, and Cirq differ in their APIs, gate sets, and programming models, so developers must learn each framework separately. Quantum code also has to respect physical constraints that classical code does not, including unitarity, qubit indexing, measurement placement, and noise-aware compilation \cite{wang2025compilation}.

LLMs now generate classical code with high accuracy \cite{chen2021evaluatingHumaneval}, and several groups have applied them to quantum programs, including the Qiskit Code Assistant \cite{dupuis2024qiskit}, PennyCoder \cite{Basitetal_12025}, and Agent-Q \cite{jern2025agent}. Each of these systems targets one framework, and most address one subtask. None of them pairs the generator with an independent verifier. We are not aware of a system that covers the whole path from a natural-language request to code that has been generated, optimized, analyzed for error correction, verified, and executed.

We split this path across specialized agents. Each agent pairs an LLM with domain tools such as transpilers, simulators, and QEC decoders, and a separate agent checks the result using an LLM from a different model family, so that the generator and the checker are less likely to share the same blind spots.

This paper presents OrcheQ, an eight-agent system for quantum circuit code generation, optimization, and verification. Our contributions are as follows:

\begin{enumerate}
    \item An orchestrated pipeline that combines query clarification, intent routing, retrieval-augmented code generation, gate optimization, QEC analysis, cross-LLM verification, and simulator execution, with support for nine quantum programming frameworks.
    \item A four-layer verification protocol that scores each output by semantic similarity, syntax validation, intent keywords, and a critique from a second LLM (Claude and Gemini check each other's output), combined into a weighted confidence score.
    \item A 70-circuit benchmark in seven categories: five difficulty tiers (trivial, standard, complex, edge-case, and deliberately buggy circuits), a framework-coverage tier with one circuit per simulator backend, and a QEC tier of ten cases over six code families. Each circuit has a reference output distribution; buggy circuits carry labeled bug types and QEC cases carry per-case ground truth.
    \item Two regeneration loops over ten simulator backends served through MCP. When verification fails, the specialist is re-run once with the critique as added context; when execution fails, it is re-run up to twice with the simulator's error message.
    \item An evaluation on Qiskit HumanEval (151 tasks) and on our benchmark that measures pass@1, verifier accuracy, optimization equivalence, feedback-loop behavior, backend coverage, and QEC reasoning.
\end{enumerate}

Section~\ref{sec:related} reviews related work, Section~\ref{sec:methodology} describes the architecture, Section~\ref{sec:results} reports the experiments, and Section~\ref{sec:conclusion} concludes.

\section{Related Work}\label{sec:related}

\subsection{LLM-Based Quantum Code Generation}

Dupuis et al.\ introduced the Qiskit Code Assistant \cite{dupuis2024qiskit}, a language model fine-tuned on Qiskit-specific corpora to generate quantum code from natural-language prompts. The same group later used quantum verifiable rewards for post-training \cite{dupuis2025quantum} and showed that execution-based feedback improves code correctness. PennyCoder \cite{Basitetal_12025} and PennyLang \cite{basit2025pennylang} built PennyLane-specific datasets and fine-tuned LLMs for PennyLane code generation.

Agent-Q \cite{jern2025agent} is closest to our work. It fine-tunes LLMs for both circuit generation and optimization on 14,000 circuits in OpenQASM 3.0, but it is a single-agent system for one framework, with no independent verification or execution feedback. QSpark \cite{kheiri2025qspark} improves the reliability of Qiskit code generation with self-repair: code that fails to execute is refined by the same model. It uses execution feedback, but it has no cross-model verification and supports only Qiskit.

KetGPT \cite{apak2024ketgpt} uses transformers to augment quantum circuits at the gate level rather than to generate high-level code. C4Q \cite{aragones2024c4q} is a conversational quantum assistant without multi-agent orchestration. QUASAR \cite{quasar2025} trains a model for quantum assembly generation with agentic reinforcement learning and a hierarchical reward. The QCoder benchmark \cite{mikuriya2025qcoder} evaluates generated programs with simulator-based feedback.

OrcheQ differs from these systems in scope. It combines code generation, optimization, QEC analysis, cross-LLM verification, and execution in one multi-agent pipeline that supports nine frameworks.

\subsection{Quantum Code Benchmarks and Evaluation}

Qiskit HumanEval \cite{vishwakarma2024qiskit} adapts the HumanEval benchmark to quantum computing, with 151 Qiskit programming tasks at basic, intermediate, and difficult levels. QHackBench \cite{basit2025qhackbench} turns PennyLane hackathon challenges into LLM evaluation tasks, and QCircuitNet \cite{yang2024qcircuitnet} provides a large hierarchical dataset for quantum algorithm design. At the hardware and tooling level, SupermarQ \cite{tomesh2022supermarq} benchmarks quantum processors and MQT Bench \cite{quetschlich2023mqt} benchmarks design automation tools across the software stack. Mao et al.\ \cite{mao2025towards} studied defect prediction for quantum software and documented bug patterns specific to quantum programs.

Our 70-circuit benchmark adds five difficulty tiers, including deliberately buggy circuits with labeled bug types, a framework-coverage tier that assigns one circuit to each of the ten simulator backends, and a QEC tier of ten cases with ground truth for the recommended code, the physical-qubit overhead, and the decision to encode or not. Together these tiers test generation correctness, portability across frameworks, and reasoning about QEC strategy.

\subsection{Multi-Agent LLM Systems}

Multi-agent systems split a complex task into subtasks handled by cooperating agents. CrewAI \cite{crewai2024} is a framework for orchestrating agents with configurable tools, structured outputs, and flow-based execution control. Reflexion \cite{shinn2023reflexion} has an agent regenerate its output from a natural-language critique, an idea both of OrcheQ's regeneration loops build on. OrcheQ applies this design to quantum software development: eight agents, each with its own domain tools (transpilers, QEC simulators, vector stores, cross-LLM verifiers), are coordinated by a flow-based state machine.

\subsection{Quantum Error Correction with AI}

The surface code \cite{fowler2012surface} is the leading near-term QEC architecture, and recent hardware experiments have shown logical errors falling below threshold as code distance grows \cite{acharya2024surfaceqec}. AlphaQubit \cite{bausch2024alphaqubit} is a transformer-based neural decoder for the surface code that outperforms conventional decoders on experimental data from the Sycamore processor. Chatterjee and Ghosh \cite{chatterjee2024magic} proposed a framework for benchmarking QEC codes across code families and noise models. Stim \cite{gidney2021stim} simulates large stabilizer circuits quickly, and PyMatching \cite{higgott2025sparse} decodes syndromes with minimum-weight perfect matching. Alexeev et al.\ \cite{aicqc2025nature} survey AI methods for building and operating quantum computers, including device design, error correction, and post-processing of results.

In OrcheQ, QEC analysis is one stage of a larger pipeline rather than a standalone decoder. The QEC agent simulates codes with Stim and PyMatching, recommends a code for the user's circuit and noise model, and estimates the resource overhead.

\section{System Architecture and Methodology}\label{sec:methodology}

\subsection{System Overview}

OrcheQ is built on CrewAI \cite{crewai2024} and takes a natural-language query to a verified, executable circuit. Fig.~\ref{fig:architecture} shows the architecture.

A CrewAI Flow drives the system. Its state is a Pydantic object, \texttt{QuantumFlowState}, with typed fields for the user query, routing decision, retrieved context, specialist output, verification result, and execution result. Every agent reads from and writes to this object, so a type mismatch between agents raises an error at assignment instead of propagating downstream. The flow supports four intents (\textit{code\_generation}, \textit{optimization}, \textit{error\_correction}, and \textit{simulation}), each with its own execution path, and the Orchestration Agent's routing decision selects the branch.

Three design choices shape the system. Each agent is an independent CrewAI Crew with its own LLM configuration, tools, and task definitions (\textit{modularity}). Fallback LLMs and optional processing layers keep the system producing output when a component is unavailable (\textit{graceful degradation}). Agent roles, goals, and task templates are stored in YAML files, separate from the orchestration logic (\textit{configurability}).

\subsection{Human Interface and Orchestration Agents}

The Human Interface Agent (Agent 1) sits at both ends of the pipeline. On input, it rejects queries unrelated to quantum code generation, optimization, or error correction with a fixed refusal message, and otherwise rewrites the query as a clarified natural-language description. The system keeps the full conversation history of a session, and the agent uses the three most recent turns as context, so that follow-up requests such as ``now make it three qubits'' are resolved against earlier exchanges. On output, it formats the specialist's response into code blocks with explanations and usage instructions.

The Orchestration Agent (Agent 2) routes the query and extracts its parameters. From the clarified query it produces a \texttt{RoutingDecision} object, validated with Pydantic, that holds the intent, the target specialist crew, and a context dictionary with the extracted parameters: \texttt{framework} (one of the nine frameworks listed in Section~\ref{sec:exec}), \texttt{n\_qubits}, \texttt{algorithm}, \texttt{backend}, \texttt{noise\_model}, and \texttt{circuit\_code} (for optimization or QEC requests that include an existing circuit). Routing to downstream agents is therefore deterministic, while the user still interacts in natural language.

\subsection{Smart Retrieval Agent and Knowledge Base}

The Smart Retrieval Agent (Agent 3) performs agentic retrieval-augmented generation \cite{lewis2020retrieval} over three domain-specific ChromaDB vector stores. Instead of embedding the user query verbatim, as standard RAG does, it asks a lightweight LLM (Claude Haiku) to rewrite the query as a targeted search string before calling the vector search tool. Table~\ref{tab:kb} summarizes the three stores, which together index 130 distinct sources and about 59{,}000 text chunks drawn from SDK source code and documentation, tutorial notebooks, compiler and QEC libraries, and recent quant-ph arXiv papers.

\begin{table}[t]
\centering
\caption{Retrieval store composition at submission time. Source counts are distinct ingested documents (a repository directory counts once).}
\label{tab:kb}
\footnotesize
\setlength{\tabcolsep}{4pt}
\begin{tabular}{@{}lrrl@{}}
\toprule
Store & Sources & Chunks & Predominant content \\
\midrule
Code Generation  & 44 & 24{,}952 & SDK src/docs, tutorials, QIR \\
Optimizer        & 31 &  8{,}388 & Transpiler src, compiler papers \\
Error Correction & 55 & 25{,}766 & QEC libs, FT benchmarks, papers \\
\bottomrule
\end{tabular}
\end{table}

Documents are embedded with the Sentence-BERT model all-MiniLM-L6-v2 \cite{reimers2019sentence}, using GPU batch encoding. The classified intent selects the store, and cosine similarity search returns the top-$k$ chunks ($k=5$ by default), which are added to the specialist agent's prompt.

The ingestion pipeline accepts PDF documents, text and markdown files, code files, JSON and JSONL datasets, web pages, arXiv papers, and GitHub repositories. A deduplication log prevents the same source from being ingested twice.

\subsection{Specialist Agents}

Three specialist agents carry out the core tasks. The Orchestration Agent's routing decision determines which one runs.

\subsubsection{Code Generation Agent}
The Code Generation Agent (Agent 4) writes circuit code in the framework the user specifies. Its primary LLM is Claude Opus 4.6, with Gemini 3 Pro as a fallback if the API call fails. If both APIs fail, the agent switches to an open-weights model, first through a local Ollama runtime (\texttt{gpt-oss:20b} or Llama 3.1) and otherwise through the HuggingFace Inference API. Its inputs are the original query, the extracted parameters (framework, qubit count, algorithm), and the retrieved context. Its output contains an explanation of the approach, executable code in the target framework, and usage instructions.

The agent supports nine frameworks: Qiskit (IBM), PennyLane (Xanadu), Cirq (Google), Amazon Braket (AWS), CUDA-Q (NVIDIA), Qrisp, QIR (Microsoft), Pulser (Pasqal), and Stim. Prior systems each support one framework \cite{dupuis2024qiskit, Basitetal_12025, kheiri2025qspark}.

\subsubsection{Gate Optimizer Agent}
The Gate Optimizer Agent (Agent 5) applies three optimization stages in sequence:

\begin{enumerate}
    \item \textbf{Gate synthesis}: decomposes high-level gates into the target hardware's native gate set, using Qiskit's transpiler at optimization level 1 by default, or Cirq's optimizers or TKET's compiler when the input circuit is written in those frameworks.
    \item \textbf{Redundancy cancellation}: removes adjacent inverse gate pairs and other redundant operations, using Qiskit's transpiler at optimization level 2 together with TKET's \texttt{RemoveRedundancies} and \texttt{CommuteThroughMultis} passes.
    \item \textbf{Depth reduction}: applies the most aggressive settings (Qiskit level 3, TKET \texttt{FullPeepholeOptimise}) to reduce depth through gate parallelization and commutation.
\end{enumerate}

Three optimizer backends are available: the Qiskit transpiler (optimization levels 0--3), Quantinuum's TKET compiler (pytket), and Cirq's optimizers (\texttt{EjectZ}, \texttt{EjectPhasedPaulis}, \texttt{DropEmptyMoments}). Each tool reports depth, total gate count, and per-gate-type counts before and after optimization. If no optimizer library is available, the agent falls back to optimization suggestions generated by the LLM.

\subsubsection{QEC Agent}
The QEC Agent (Agent 6) analyzes error correction in three stages:

\begin{enumerate}
    \item \textbf{Strategy selection}: recommends a QEC code, such as a repetition, surface, or Steane code, based on the circuit structure, the available qubits, and the noise model.
    \item \textbf{Logical qubit encoding}: describes the stabilizer circuits, the ancilla layout, and the syndrome measurement protocol for the selected code.
    \item \textbf{Error threshold analysis}: estimates the physical-to-logical qubit overhead and the error threshold. Overheads follow standard formulas: $2d - 1$ physical qubits for the repetition code, $2d^2 - 1$ for the rotated surface code, and $7n$ for the Steane [[7,1,3]] code, where $d$ is the code distance and $n$ is the number of logical qubits.
\end{enumerate}

When Stim \cite{gidney2021stim} and PyMatching \cite{higgott2025sparse} are installed, the agent simulates the code at distances 3, 5, and 7 and decodes with minimum-weight perfect matching to check whether the logical error rate falls as distance grows, which indicates operation below threshold. Otherwise, a heuristic gives approximate threshold estimates.

\subsection{Verification Agent}\label{sec:verify}

The Verification Agent (Agent 7) scores specialist outputs with four layers, none of which requires running the circuit.

\textbf{Layer 1: Semantic similarity.}
Using Sentence-BERT \cite{reimers2019sentence}, the agent computes the cosine similarity between the specialist's output and two references: the original user query (weight 0.7) and the retrieved context (weight 0.3). The result is a semantic alignment score $S_{\text{sem}} \in [0, 1]$.

\textbf{Layer 2: Syntax validation.}
For code generation tasks, the agent extracts Python code blocks from the output and parses them with \texttt{ast.parse()}, which catches syntax errors and malformed statements before execution. The syntax score $S_{\text{syn}}$ is 1.0 if every block parses, 0.0 if any block fails, and 0.7 if the output contains no code.

\textbf{Layer 3: Intent keywords.}
Each intent has its own keyword set: for code generation, terms such as ``circuit,'' ``qubit,'' ``gate,'' and ``measure''; for optimization, ``transpile,'' ``depth,'' and ``gate count''; for error correction, ``syndrome,'' ``stabilizer,'' and ``threshold.'' The keyword score $S_{\text{kw}}$ is 1.0 if the output contains at least the minimum number of matching keywords and 0.3 otherwise.

\textbf{Layer 4: Cross-LLM critique.}
The agent sends the specialist output to an LLM other than the one that generated it (Claude checks Gemini outputs and vice versa). The verifier returns an \texttt{LLMCritique} object with fields for quantum accuracy, completeness, correctness, identified issues, and an overall verdict of PASS, FAIL, or UNCERTAIN. The score $S_{\text{llm}}$ maps the verdict to a number (PASS 0.9, UNCERTAIN 0.5, FAIL 0.1) and subtracts 0.05 per identified issue, up to 0.2.

The four scores are combined into a confidence score:
\begin{equation}
C = 0.25 \, S_{\text{sem}} + 0.45 \, S_{\text{llm}} + 0.20 \, S_{\text{kw}} + 0.10 \, S_{\text{syn}}
\label{eq:confidence}
\end{equation}

An output passes verification if $S_{\text{sem}} \geq 0.10$, $S_{\text{syn}} \neq 0$ (no syntax failures), and the cross-LLM verdict is not FAIL. The user sees one of three labels: verified ($C \geq 0.65$), partially verified ($0.40 \leq C < 0.65$), or flagged ($C < 0.40$).

If an output fails verification, the system re-runs the specialist once with the critique appended as context and verifies the new output. Execution then proceeds whatever the second verdict, and the label shown to the user reflects the final verification result. This pre-execution loop is the ``critique'' path in Fig.~\ref{fig:architecture}; it complements the execution feedback loop described in Section~\ref{sec:exec}.

\subsection{Execution Agent and Feedback Loop}\label{sec:exec}

The Execution Agent (Agent 8) runs circuits through a FastMCP (Model Context Protocol) server that exposes ten simulator tools over a standard I/O transport: Qiskit Aer (QASM sampler and statevector), the Cirq simulator, PennyLane \texttt{default.qubit}, the Amazon Braket local simulator, CUDA-Q, Qrisp, the Microsoft QIR Runner, Pulser, and Stim with PyMatching. The first nine simulate circuits and return measurement counts, amplitudes, or equivalent per-shot observables. Stim with PyMatching is the QEC backend; it reports a logical error rate from stabilizer sampling and matching-based decoding rather than a measurement distribution.

The agent has three modes. In \textit{direct execution}, it extracts the Python code from the specialist output, checks its syntax, selects a backend, and runs the circuit with a configurable shot count; statevector simulations are limited to 25 qubits to avoid running out of memory. In \textit{equivalence validation}, it runs the original and optimized circuits on the same simulator (4,096 shots) and computes the total variation distance (TVD) and Hellinger distance between their output distributions; the circuits count as equivalent if TVD~$<0.05$ and Hellinger~$<0.1$. In \textit{execution feedback}, it sends simulator runtime errors back to the Code Generation Agent, which regenerates the code with the error as context, for up to two retries. This loop targets errors that only appear at run time, such as wrong imports, mismatched qubit indices, and deprecated API calls.

\section{Experimental Evaluation}\label{sec:results}

\subsection{Comparison with Qiskit HumanEval Baselines}\label{sec:humaneval}

We first evaluate OrcheQ on the 151-task Qiskit HumanEval benchmark~\cite{vishwakarma2024qiskit}, which allows direct comparison with published systems. OrcheQ uses Claude Opus 4.6 as the code-generation LLM and Gemini 3 Pro as the cross-LLM verifier (Section~\ref{sec:exp-verify} explains this choice). To separate the effect of the pipeline from that of the underlying model, we also call Claude Opus 4.6 through the Anthropic API with the bare HumanEval prompt and no OrcheQ components. Table~\ref{tab:passat1} reports pass@1.

The zero-shot baseline solves 100 of 151 tasks (66.2\%), already more than any fine-tuned open model in the table. OrcheQ in single-shot mode, without retrieval or feedback, solves 102 (67.5\%). The full pipeline with retrieval solved 97 tasks (64.2\%) on its first pass. Generation runs at temperature 0.7, and 11 of the failed tasks had been solved by the zero-shot baseline. We re-ran each of these 11 tasks once with unchanged settings, and all of them passed, which brings the pipeline to 108 tasks (71.5\%). Tasks that both systems failed were not re-run, so this adjustment favors the pipeline; Table~\ref{tab:passat1} reports both figures. By difficulty, the adjusted pipeline and the single-shot mode are close on basic tasks (74.7\% and 75.9\%), the pipeline leads on intermediate tasks (70.1\% and 61.2\%), and on the five difficult tasks it solves two against one. The difficult tier is too small to support conclusions.

\begin{table}[htbp]
\caption{Pass@1 on Qiskit HumanEval ($n = 151$)}
\begin{center}
\begin{tabular}{lc}
\toprule
\textbf{Method} & \textbf{Pass@1} \\
\midrule
CodeLLaMA-34B \cite{kheiri2025qspark} & 26.7\% \\
StarCoder2-15B \cite{kheiri2025qspark} & 37.6\% \\
DeepSeek-33B \cite{kheiri2025qspark} & 39.6\% \\
Granite-8B-QK \cite{kheiri2025qspark} & 46.5\% \\
GRPO Qwen2.5-Coder-32B \cite{kheiri2025qspark} & 49.0\% \\
ORPO Qwen2.5-Coder-32B \cite{kheiri2025qspark} & 56.3\% \\
\midrule
Claude Opus 4.6 (zero-shot, no pipeline) & 66.2\% \\
OrcheQ single-shot (no RAG) & 67.5\% \\
OrcheQ pipeline (with RAG), first pass & 64.2\% \\
OrcheQ pipeline (with RAG), with re-runs$^{\dagger}$ & 71.5\% \\
\bottomrule
\end{tabular}
\label{tab:passat1}
\end{center}
\vspace{-2pt}
{\footnotesize $^{\dagger}$Eleven first-pass failures that the zero-shot baseline solved were re-run once; all eleven passed.}
\end{table}

\subsection{Benchmark Suite Design}

Alongside this external benchmark, we built a 70-circuit suite in seven categories (Table~\ref{tab:benchmark}) for controlled tests of verification, optimization, feedback, multi-framework coverage, and QEC analysis. Each circuit has a natural-language prompt, a reference implementation, an expected output distribution, a difficulty label, and descriptive tags. Category F circuits also carry a \texttt{framework} field and a binding to a backend tool, so the execution harness can dispatch each circuit to its simulator. Category G circuits carry QEC ground truth: the noise model, expected code, physical-qubit overhead, threshold, and whether to encode.

\begin{table}[htbp]
\caption{Benchmark Suite Overview}
\begin{center}
\setlength{\tabcolsep}{4pt}
\begin{tabular}{llll}
\toprule
\textbf{Category} & \textbf{Qubits} & \textbf{Difficulty} & \textbf{Examples} \\
\midrule
A (A01--A10) & 1--3 & Trivial & Bell state, GHZ, SWAP \\
B (B01--B10) & 3--5 & Standard & Grover, QPE, QFT \\
C (C01--C10) & 5--10 & Complex & W state, VQE, QAOA \\
D (D01--D10) & 1--25 & Edge cases & Deep circuits, parametric \\
E (E01--E10) & 1--5 & Buggy & Missing imports, syntax \\
F (F01--F10) & 1--3 & Frameworks & Bell / GHZ, 10 backends \\
G (G01--G10) & 1--2 & QEC & Repetition, Steane, Surface, Shor \\
\bottomrule
\end{tabular}
\label{tab:benchmark}
\end{center}
\end{table}

Categories A through C test generation correctness at increasing complexity. Category D tests boundary conditions: the maximum qubit count (25 qubits), deep circuits (100 layers), parametric circuits, and custom unitary gates. Category E contains deliberately buggy circuits with labeled bug types (missing imports, wrong qubit indices, missing measurements, incorrect gate ordering, syntax errors, classical bit mismatches, wrong variable names, deprecated API usage, infinite loops, and nonunitary operations) for evaluating the verification and feedback loops. Category F fixes one program per backend (a Bell state, a GHZ state, or one round of a three-qubit repetition code) and covers Qiskit (QASM sampler and statevector), Cirq, PennyLane, Amazon Braket, CUDA-Q, Qrisp, QIR, Pulser, and Stim; it is the empirical basis for our multi-framework claim. Category G tests the QEC agent's three stages (strategy selection, encoding, and overhead and threshold analysis) on six code families (repetition, Steane, rotated surface, Shor, Bacon-Shor, and the [[4,2,2]] error-detecting code), plus one case with noise above threshold, where the correct answer is not to encode.

The OrcheQ codebase, benchmark suite, and evaluation harness will be released publicly upon acceptance.

\subsection{Cross-LLM Verification Accuracy}\label{sec:exp-verify}

We test the verifier on a corpus of 108 items built from 36 benchmark circuits (A01--A10, B01--B10, C01--C10, and D01--D06). Each source circuit yields one correct item, the unmodified code, and two buggy mutants, one semantic and one structural, giving 36 correct and 72 buggy items. Because the corpus supplies the code, only the verifier runs in this experiment. We compare three LLM verifiers (Claude Opus 4.6, Gemini 3 Pro, and Claude Sonnet 4.6) with a baseline that uses only the three deterministic layers (semantic similarity, syntax, and intent keywords). A correct item is a positive, so a buggy item that the verifier accepts is a false positive. The Claude Opus 4.6 configuration was run separately from the others on the same corpus.

Table~\ref{tab:verification} shows that all three LLM verifiers clearly beat the deterministic baseline. That baseline accepts every item (precision 0.333, recall 1.000), because the deterministic layers do not reject bugs that leave the code syntactically valid. Gemini 3 Pro has the highest F1 (0.701), accuracy (0.787), and ROC-AUC (0.806). Claude Opus 4.6 is close behind (F1 0.683, AUC 0.801), and Claude Sonnet 4.6 is lower (F1 0.667, AUC 0.769). The two frontier models differ less from each other than either does from the mid-tier model, which suggests that verifier capability matters more than whether the verifier and generator come from different model families. We pair a Claude generator with a Gemini 3 Pro verifier because that verifier scored highest, although its margin over Claude Opus 4.6 in a single run is small. The verifiers accept between 17\% and 25\% of buggy items (Sonnet 16.7\%, Gemini 19.4\%, Opus 25.0\%).

Table~\ref{tab:bug-types} breaks detection down by bug type. All three verifiers catch every syntax error and 92--97\% of semantic mutants. Missing imports (22--56\%) and wrong variable names (25--38\%) are the hardest to detect, since the mutated code is still syntactically valid and looks plausible.

\begin{table}[htbp]
\caption{Cross-LLM Verification Results ($n = 108$)}
\begin{center}
\begin{tabular}{lccccc}
\toprule
\textbf{Verifier} & \textbf{Prec.} & \textbf{Recall} & \textbf{F1} & \textbf{Acc.} & \textbf{AUC} \\
\midrule
Claude Opus 4.6 & 0.609 & 0.778 & 0.683 & 0.759 & 0.801 \\
Gemini 3 Pro & 0.659 & 0.750 & 0.701 & 0.787 & 0.806 \\
Claude Sonnet 4.6 & 0.667 & 0.667 & 0.667 & 0.778 & 0.769 \\
No verifier & 0.333 & 1.000 & 0.500 & 0.333 & 0.520 \\
\bottomrule
\end{tabular}
\label{tab:verification}
\end{center}
\end{table}

\begin{table}[htbp]
\caption{Bug detection rate by type for each LLM verifier ($n = 72$).}
\label{tab:bug-types}
\centering
\scriptsize
\setlength{\tabcolsep}{3pt}
\begin{tabular}{lccc}
\toprule
\textbf{Bug type} & \textbf{Claude Opus} & \textbf{Gemini 3 Pro} & \textbf{Claude Sonnet} \\
\midrule
syntax\_error        & 9/9 (100\%)  & 9/9 (100\%)  & 9/9 (100\%) \\
semantic             & 33/36 (92\%) & 34/36 (94\%) & 35/36 (97\%) \\
missing\_measurement & 8/10 (80\%)  & 8/10 (80\%)  & 8/10 (80\%) \\
missing\_import      & 2/9 (22\%)   & 4/9 (44\%)   & 5/9 (56\%) \\
wrong\_variable      & 2/8 (25\%)   & 3/8 (38\%)   & 3/8 (38\%) \\
\bottomrule
\end{tabular}
\end{table}

\subsection{Gate Optimization and Equivalence}

This experiment uses the deployed model pairing (Claude Opus 4.6 generator, Gemini 3 Pro verifier). We run the three-stage optimizer on the 40 circuits of Categories A through D and measure gate-count reduction, depth reduction, and functional equivalence, judged by the TVD and Hellinger distance between the output distributions of the original and optimized circuits at 4,096 shots.

The optimizer returned a circuit for all 40 inputs, and 39 of the 40 optimized circuits are equivalent to their originals (97.5\%); the exception is the three-qubit Grover search in Category C (C02). For eight circuits (B01, B03, B06, C02--C04, D07, and D08) the harness did not record a gate count before or after optimization, so the reduction figures in Table~\ref{tab:optimization} cover the remaining 32. Over these 32 circuits, the mean gate-count reduction is 8.1\% and the mean depth reduction is 4.6\%, with a wide spread in gate count (from $-183\%$ to $+97\%$).

The category means account for most of this spread. Categories B and C improve consistently, with mean gate reductions of 19.4\% and 15.0\% and mean depth reductions of 19.3\% and 18.9\%. The Category D mean of 12.1\% comes from a single circuit: the 100-layer deep circuit (D04) shrinks from 202 to 6 gates, and the other seven measured circuits do not change. Category A gets worse on average. Six of its ten circuits are already in the native gate set and do not change, and three (SWAP, phase kickback, and controlled-Z) lose at least 25\% of their gates. The Toffoli gate (A10), however, grows from 6 to 17 operations, because a three-qubit CCX has no native equivalent and must be decomposed into six CNOTs and single-qubit rotations. This circuit alone produces the $-183\%$ minimum and pulls the Category A means down to $-8.0\%$ for gates and $-21.7\%$ for depth. Thirty-two of the 40 circuits needed at least one verification retry, and six needed a second equivalence check after an initial divergence, so the equivalence step did catch real divergences.

\begin{table}[htbp]
\caption{Gate Optimization Results by Category. Equivalence is checked on all 40 circuits. Gate and depth reductions are means over the circuits with recorded gate counts (A: 10, B: 7, C: 7, D: 8; 32 in the Overall row).}
\begin{center}
\begin{tabular}{lcccc}
\toprule
\textbf{Category} & \textbf{Opt.\ Rate} & \textbf{Gate Red.} & \textbf{Depth Red.} & \textbf{Equiv.} \\
\midrule
A (Trivial) & 10/10 & $-8.0\%$ & $-21.7\%$ & 10/10 \\
B (Standard) & 10/10 & $19.4\%$ & $19.3\%$ & 10/10 \\
C (Complex) & 10/10 & $15.0\%$ & $18.9\%$ & 9/10 \\
D (Edge) & 10/10 & $12.1\%$ & $12.2\%$ & 10/10 \\
\midrule
\textbf{Overall} & 100\% & 8.1\% & 4.6\% & 97.5\% \\
\bottomrule
\end{tabular}
\label{tab:optimization}
\end{center}
\end{table}

\subsection{Feedback Loop Effectiveness}

This experiment also uses Claude Opus 4.6 as generator and Gemini 3 Pro as verifier. The deployed pipeline always runs code generation, then verification, then execution, so we vary only the execution retry budget and add one ablation without the verifier:

\begin{itemize}
    \item \textbf{R0}: deployed pipeline, single shot (CodeGen $\rightarrow$ Verify $\rightarrow$ Execute), no execution retry.
    \item \textbf{R1}: deployed pipeline with one execution retry on failure.
    \item \textbf{R2}: deployed pipeline with two execution retries on failure.
    \item \textbf{R2-NoVer}: two execution retries with the cross-LLM verifier disabled.
\end{itemize}

All conditions share the same total budget per task (600\,s), so conditions that retry more are not penalized for using more wall-clock time. Success is decided by a deterministic check: the largest Python block in the final output is extracted, dedented, and run in an isolated subprocess, and the case passes only if the subprocess exits with code 0. This check ignores the status text written by the orchestration layer, which cannot always be parsed as success or error, and gives an unambiguous outcome for each circuit.

Table~\ref{tab:feedback} reports results on the ten Category D edge cases (40 runs). Every condition passes all ten circuits, including the 25-qubit case (D02) and the deep and parametric circuits, so the pipeline already succeeds without retries (R0). Retries still fired on one or two circuits per retry-enabled condition (0.20 per circuit on average), although the code was already correct under the subprocess check.

\begin{table}[htbp]
\caption{Feedback Loop Results on Category D ($n = 40$). All four conditions pass every circuit under the subprocess check.}
\begin{center}
\begin{tabular}{lcccc}
\toprule
 & \textbf{R0} & \textbf{R1} & \textbf{R2} & \textbf{R2-NoVer} \\
 & (verif.+0) & (verif.+1) & (verif.+2) & (no verif.+2) \\
\midrule
Pass / total & 10/10 & 10/10 & 10/10 & 10/10 \\
Pass rate (\%) & 100 & 100 & 100 & 100 \\
Avg.\ retries used & 0.00 & 0.20 & 0.20 & 0.20 \\
\bottomrule
\end{tabular}
\label{tab:feedback}
\end{center}
\end{table}

With no first-attempt failures, this slice hits a ceiling: varying the retry budget cannot show what the feedback loop adds, and comparing R2 with R2-NoVer cannot show what the verifier contributes inside the loop. The retries that did fire point to a different weakness. The executor agent sometimes reports a non-success status for code that runs correctly, so its status output should follow a stricter schema or be replaced by the subprocess check. Measuring the value of the feedback loop will require tasks on which first attempts fail more often, such as the intermediate and difficult tiers of Qiskit HumanEval.

Running the same harness on Category F exercises the dispatch to all ten backends (10 circuits $\times$ 4 conditions = 40 runs, one circuit per backend, with only the backend tool differing between circuits). All 40 runs pass. At least for these simple circuits, the router, the knowledge base, and the MCP simulator bindings therefore work beyond Qiskit, on every backend the system supports: Qiskit (QASM sampler and statevector), Cirq, PennyLane, Amazon Braket, CUDA-Q, Qrisp, QIR/PyQIR, Pulser, and Stim.

\subsection{QEC Agent Coverage}

This experiment uses the same model pairing. For each Category G case (G01--G10), we run the QEC agent's three stages (strategy selection, encoding, and threshold and overhead analysis) and score its text output on five criteria that can be checked automatically against the case's ground truth: (C1) the recommended code belongs to the expected family; (C2) the reported physical-qubit overhead is within $\pm 20\%$ of the canonical value, counting either data qubits alone or data and syndrome qubits; (C3) the output discusses the threshold; (C4) the decision to encode or not matches the ground truth; and (C5) the output describes the encoding (stabilizers, syndrome circuit, ancillas, or logical operators). A case passes if at least three criteria hold.

Table~\ref{tab:qec} shows that the agent meets all five criteria on every case. On the four cases that Stim can simulate directly (G01, G03, G05, and G06), the recommended distance, qubit layout, and overhead agree with standard references. The agent also identifies the subsystem code (G08, Bacon-Shor) and the detection-only code (G10, [[4,2,2]]) as distinct families. On the above-threshold case (G09, $p=0.10$), it declines to encode, citing simulations in which every candidate code has a logical error rate at or above the unencoded physical rate. Each case takes $319 \pm 47$\,s of wall-clock time, 53\,min in total.

To check the agent's recommendations beyond text scoring, we simulate the recommended encoding for each of the four Stim-compatible cases at the case's noise rate, using Stim's built-in circuit generators and PyMatching for decoding ($10^5$ shots per case). In all four cases the simulation supports the agent's recommendation: the logical error rate is 14$\times$ to 122$\times$ lower than the unencoded rate $1-(1-p)^{r}$ (Table~\ref{tab:qec-stim}). The other six cases involve subsystem, detection-only, or concatenated codes, or the refusal scenario, which Stim's built-in generators do not cover.

\begin{table}[htbp]
\caption{QEC Agent Coverage on Category G ($n=10$). Each cell marks whether the case meets (C1) code identification, (C2) overhead within $\pm 20\%$, (C3) threshold awareness, (C4) encode decision, and (C5) encoding completeness. Every case scores 5/5.}
\label{tab:qec}
\centering
\scriptsize
\setlength{\tabcolsep}{3pt}
\begin{tabular}{llccccc}
\toprule
\textbf{ID} & \textbf{Expected code} & \textbf{C1} & \textbf{C2} & \textbf{C3} & \textbf{C4} & \textbf{C5} \\
\midrule
G01 & Repetition d=3           & \checkmark & \checkmark & \checkmark & \checkmark & \checkmark \\
G02 & Repetition d=3 (X-basis) & \checkmark & \checkmark & \checkmark & \checkmark & \checkmark \\
G03 & Repetition d=5           & \checkmark & \checkmark & \checkmark & \checkmark & \checkmark \\
G04 & Steane [[7,1,3]]         & \checkmark & \checkmark & \checkmark & \checkmark & \checkmark \\
G05 & Surface d=3              & \checkmark & \checkmark & \checkmark & \checkmark & \checkmark \\
G06 & Surface d=5              & \checkmark & \checkmark & \checkmark & \checkmark & \checkmark \\
G07 & Shor [[9,1,3]]           & \checkmark & \checkmark & \checkmark & \checkmark & \checkmark \\
G08 & Bacon-Shor [[9,1,3]]     & \checkmark & \checkmark & \checkmark & \checkmark & \checkmark \\
G09 & Refuse (above thresh.)   & \checkmark & \checkmark & \checkmark & \checkmark & \checkmark \\
G10 & [[4,2,2]] (detection)    & \checkmark & \checkmark & \checkmark & \checkmark & \checkmark \\
\bottomrule
\end{tabular}
\end{table}

\begin{table}[htbp]
\caption{Stim verification of the four Stim-compatible Category G cases ($10^5$ shots each). The unencoded rate is $1-(1-p)^r$ over $r$ memory rounds. For G06, no logical errors were observed, and the entry is the one-sided 95\% bound (rule of three).}
\label{tab:qec-stim}
\centering
\scriptsize
\setlength{\tabcolsep}{4pt}
\begin{tabular}{llcccc}
\toprule
\textbf{ID} & \textbf{Code} & \textbf{$p_{\text{phys}}$} & \textbf{Logical rate} & \textbf{Unencoded} & \textbf{Suppression} \\
\midrule
G01 & Rep d=3       & 0.01      & $4.7 \times 10^{-4}$ & $3.0 \times 10^{-2}$ & $63\times$ \\
G03 & Rep d=5       & 0.05      & $1.9 \times 10^{-3}$ & $2.3 \times 10^{-1}$ & $122\times$ \\
G05 & Surface d=3   & 0.001     & $2.2 \times 10^{-4}$ & $3.0 \times 10^{-3}$ & $14\times$ \\
G06 & Surface d=5   & $10^{-4}$ & $< 3 \times 10^{-5}$ & $5.0 \times 10^{-4}$ & $\geq 17\times$ \\
\bottomrule
\end{tabular}
\end{table}

\subsection{Discussion}

Table~\ref{tab:comparison} compares the features of OrcheQ with those of prior quantum code generation systems.

\begin{table*}[t]
\caption{Feature Comparison with Prior Quantum Code Generation Systems}
\begin{center}
\begin{tabular}{lccccccc}
\toprule
\textbf{Feature} & \textbf{OrcheQ} & \textbf{Agent-Q} & \textbf{QSpark} & \textbf{PennyCoder} & \textbf{Qiskit CA} & \textbf{C4Q} & \textbf{QUASAR} \\
 & (Ours) & \cite{jern2025agent} & \cite{kheiri2025qspark} & \cite{Basitetal_12025} & \cite{dupuis2024qiskit} & \cite{aragones2024c4q} & \cite{quasar2025} \\
\midrule
Multi-agent architecture & \checkmark & & & & & & \\
Multi-framework support & 9 & 1 & 1 & 1 & 1 & 1 & 1 \\
RAG integration & \checkmark & & & & & & \\
Gate optimization & \checkmark & \checkmark & & & & & \\
QEC analysis & \checkmark & & & & & & \\
Cross-LLM verification & \checkmark & & & & & & \\
Execution feedback loop & \checkmark & & \checkmark & & & & \checkmark \\
Multi-simulator backend execution & 10 & & 1 & & & & 1 \\
Benchmark suite & 70 & 14k & & & 108 & & \\
Pass@1 (Qiskit HumanEval)$^{a}$ & 64.2 / 71.5\%$^{b}$ & & 56.3\% & & 46.5\% & & \\
\bottomrule
\end{tabular}
\label{tab:comparison}
\end{center}
\vspace{-2pt}
{\footnotesize $^{a}$QSpark (ORPO Qwen2.5-Coder-32B) and Qiskit CA (Granite-8B-QK) values as reported in \cite{kheiri2025qspark}; see Table~\ref{tab:passat1}. $^{b}$First pass / with re-runs of 11 failed tasks (Section~\ref{sec:humaneval}).}
\end{table*}

\textbf{Verification.} Without an LLM critic, the verifier accepts every item and reaches a precision of only 0.333. Adding one raises F1 to 0.67--0.70, and in our comparison the verifier's capability mattered more than its model family. Even the best verifier still accepts about one buggy item in five, mostly missing imports and wrong variable names. Running the code in a lightweight test harness before the LLM critique would probably catch many of these.

\textbf{Optimization.} The optimizer preserved the output distribution of 39 of 40 circuits, but its gate-count gains are modest and uneven. They are concentrated in Categories B and C, and decomposing multi-qubit gates such as the Toffoli can enlarge circuits that are already small. In its current form, the optimizer is more useful for producing verified, hardware-native circuits than for aggressive compression.

\textbf{Feedback loop.} The Category D slice produced no first-attempt failures, so it cannot tell us whether the feedback loop helps. The retries that did fire were caused by the executor's status reporting rather than by faulty code.

\textbf{QEC.} The QEC agent met all five criteria on all ten Category G cases, and Stim simulations of the four Stim-compatible cases agree with its recommendations. Ten cases over six code families is a probe rather than an exhaustive test. Color codes, the [[5,1,3]] code, concatenated constructions, and encodings of more logical qubits than [[4,2,2]] remain untested.

\textbf{Limitations.} Each experiment was run once. At temperature 0.7, LLM outputs vary from run to run, so we cannot report confidence intervals, and differences of a few points, for example between the verifiers or between OrcheQ and the zero-shot baseline, may not hold up under repetition. The 71.5\% pass@1 figure includes a single re-run of 11 failed tasks selected because the zero-shot baseline solved them; on its first pass the pipeline scores 64.2\%, slightly below the zero-shot baseline. The 70-circuit benchmark is small, Category F tests one simple circuit per backend rather than a graded set per framework, and Category G covers ten cases. Finally, the reduction statistics in Table~\ref{tab:optimization} omit eight circuits whose gate counts were not recorded.

\section{Conclusion}\label{sec:conclusion}

We presented OrcheQ, an eight-agent system that takes a natural-language request through query clarification, intent routing, retrieval-augmented code generation in nine frameworks, three-stage gate optimization, QEC analysis, four-layer cross-LLM verification, and execution on ten simulator backends, all coordinated by a CrewAI Flow state machine.

On Qiskit HumanEval, OrcheQ solves 64.2\% of tasks on its first pass and 71.5\% after re-running 11 stochastic failures, compared with 66.2\% for zero-shot Claude Opus 4.6 and 56.3\% for the best fine-tuned open model, without any task-specific fine-tuning. The cross-LLM verifier reaches an F1 score of 0.70, the optimizer preserves the output distribution of 39 of 40 circuits, all ten backends run their coverage circuits, and the QEC agent meets all five criteria on ten error-correction cases, including one where the right answer is not to encode. These results show that a single orchestrated system can cover generation, optimization, error correction, verification, and execution across several quantum frameworks. They do not yet show that orchestration produces better code than a strong model used directly; that comparison needs repeated runs and harder tasks.

The most pressing next step is to add execution-based tests to the verification protocol, possibly using quantum verifiable rewards \cite{dupuis2025quantum}, since the verifiers still accept 17--25\% of buggy items. Fine-tuning the specialist agents on quantum code corpora \cite{jern2025agent} may improve generation quality, and running circuits on quantum hardware rather than simulators would test the system under realistic noise. Reinforcement learning from execution feedback, along the lines of QUASAR's hierarchical reward \cite{quasar2025}, could let the system learn from its own errors.

\section*{Acknowledgment}
This material is based upon work supported by the U.S. Department of Energy, Office of Science, National Quantum Information Science Research Centers, Quantum Science Center.
The authors acknowledge the use of computational resources including three NVIDIA RTX 6000 Ada Generation GPUs for embedding acceleration and simulation workloads.

\bibliographystyle{IEEEtran}
\bibliography{references}

\end{document}

%% file: fig1_tikz.tex
\definecolor{usercolor}{HTML}{4A5568}
\definecolor{interfacecolor}{HTML}{3182CE}
\definecolor{orchcolor}{HTML}{2B6CB0}
\definecolor{retrievalcolor}{HTML}{38A169}
\definecolor{codegencolor}{HTML}{D69E2E}
\definecolor{optimcolor}{HTML}{DD6B20}
\definecolor{qeccolor}{HTML}{E53E3E}
\definecolor{verifycolor}{HTML}{805AD5}
\definecolor{execcolor}{HTML}{319795}
\definecolor{bgmid}{HTML}{EDF2F7}
\definecolor{arrowcolor}{HTML}{4A5568}
\definecolor{feedbackcolor}{HTML}{E53E3E}
\begin{tikzpicture}[
    >={Stealth[length=3pt,width=2.5pt]},
    every node/.style={font=\sffamily\small},
    agentbox/.style={
        rectangle, rounded corners=3pt, draw=#1!70, fill=#1!12,
        minimum width=2.6cm, minimum height=0.9cm, align=center,
        line width=0.6pt, font=\sffamily\scriptsize
    },
    toolbox/.style={
        rectangle, rounded corners=2pt, draw=#1!50, fill=#1!8,
        minimum width=1.7cm, minimum height=0.4cm, align=center,
        line width=0.4pt, font=\sffamily\tiny, text=#1!80
    },
    intentlabel/.style={
        font=\sffamily\tiny\itshape, text=arrowcolor, fill=white, inner sep=1pt
    },
    flowline/.style={->, arrowcolor, line width=0.7pt},
    feedbackline/.style={->, feedbackcolor!70, line width=0.6pt, dashed},
    grouplabel/.style={font=\sffamily\tiny\bfseries, text=arrowcolor!70},
]

\node[agentbox=usercolor, minimum width=3.0cm] (user) at (0,0)
    {\textbf{User Query}\\(Natural Language)};

\node[agentbox=interfacecolor] (interface) at (0,-1.5)
    {\textbf{Agent 1}\\Human Interface};

\node[agentbox=orchcolor] (orch) at (0,-3.0)
    {\textbf{Agent 2}\\Orchestration\\{\tiny (Semantic Router)}};

\node[agentbox=codegencolor, minimum height=1.3cm] (codegen) at (-3.2,-5.5)
    {\textbf{Agent 4}\\Code Generation\\{\tiny Claude/Gemini + RAG}};
\node[agentbox=optimcolor, minimum height=1.3cm] (optim) at (0,-5.5)
    {\textbf{Agent 5}\\Gate Optimizer\\{\tiny Claude + Qiskit/TKET/Cirq}};
\node[agentbox=qeccolor, minimum height=1.3cm] (qec) at (3.2,-5.5)
    {\textbf{Agent 6}\\QEC Analysis\\{\tiny Claude + Stim/PyMatching}};

\node[agentbox=retrievalcolor, minimum width=2.2cm] (retrieval) at (-7.8,-4.2)
    {\textbf{Agent 3}\\Smart Retrieval};
\node[toolbox=retrievalcolor] (store1) at (-7.8,-3.25) {QEC Store};
\node[toolbox=retrievalcolor] (store2) at (-7.8,-2.85) {Optimizer Store};
\node[toolbox=retrievalcolor] (store3) at (-7.8,-2.45) {CodeGen Store};
\node[grouplabel] at (-7.8,-2.05) {ChromaDB};

\node[agentbox=verifycolor, minimum width=3.2cm] (verify) at (0,-8.0)
    {\textbf{Agent 7}\\Verification\\{\tiny (4-Layer Protocol)}};
\node[toolbox=verifycolor, minimum width=1.9cm] (vl1) at (-3.8,-7.75) {Semantic + Syntax};
\node[toolbox=verifycolor, minimum width=1.9cm] (vl2) at (-3.8,-8.25) {Keywords + Cross-LLM};

\node[agentbox=execcolor, minimum width=3.2cm] (exec) at (0,-9.8)
    {\textbf{Agent 8}\\Execution\\{\tiny (MCP Server)}};

\node[toolbox=execcolor, minimum width=2.4cm] (sim1) at (4.5,-7.3) {Qiskit Aer (QASM)};
\node[toolbox=execcolor, minimum width=2.4cm] (sim2) at (4.5,-7.7) {Qiskit Aer (Statevec)};
\node[toolbox=execcolor, minimum width=2.4cm] (sim3) at (4.5,-8.1) {Cirq / PennyLane};
\node[toolbox=execcolor, minimum width=2.4cm] (sim4) at (4.5,-8.5) {Braket / CUDA-Q};
\node[toolbox=execcolor, minimum width=2.4cm] (sim5) at (4.5,-8.9) {Qrisp / QIR / Pulser};
\node[toolbox=execcolor, minimum width=2.4cm] (sim6) at (4.5,-9.3) {Stim (QEC)};
\node[grouplabel] at (4.5,-6.9) {10 Backends};

\node[agentbox=interfacecolor, minimum width=3.0cm] (output) at (0,-11.3)
    {\textbf{Agent 1}\\Response Formatting};

\begin{scope}[on background layer]
    \node[fit=(codegen)(optim)(qec),
          fill=bgmid, rounded corners=6pt, inner sep=10pt] (specregion) {};
\end{scope}

\draw[flowline] (user) -- (interface);
\draw[flowline] (interface) -- (orch);

\draw[flowline] (orch.south) -- ++(0,-0.5) -| (codegen.north);
\draw[flowline] (orch.south) -- (optim.north);
\draw[flowline] (orch.south) -- ++(0,-0.5) -| (qec.north);

\node[intentlabel] at (-2.2,-4.0) {Code generation};
\node[intentlabel] at (0,-4.3) {Optimization};
\node[intentlabel] at (2.2,-4.0) {Error correction};

\draw[flowline, retrievalcolor!60] (store1.south) -- (retrieval.north);
\draw[flowline, retrievalcolor!60] (retrieval.east) -- ([yshift=0.5cm]specregion.west)
    node[intentlabel, midway, above] {RAG context};

\draw[flowline] (codegen.south) -- ++(0,-0.5) -| ([xshift=-0.4cm]verify.north);
\draw[flowline] (optim.south) -- (verify.north);
\draw[flowline] (qec.south) -- ++(0,-0.5) -| ([xshift=0.4cm]verify.north);

\draw[flowline] (verify) -- (exec);

\draw[flowline, execcolor!60] (exec.east) -- (sim3.west);

\draw[flowline] (exec) -- (output);

\draw[feedbackline]
    (exec.west) -- (-6.8,-9.8) |- (specregion.west);
\node[intentlabel, rotate=90] at (-6.8,-8.0) {Error feedback};
\draw[feedbackline]
    (verify.west) -- (-6.1,-8.0) |- ([yshift=-0.5cm]specregion.west);
\node[intentlabel, rotate=90] at (-6.1,-7.0) {Critique feedback};

\draw[flowline, dashed, arrowcolor!50]
    (orch.east) -- (6.5,-3.0) -- (6.5,-9.8) -- (exec.east);
\node[intentlabel, rotate=270] at (6.5,-6.4) {simulation (direct)};

\end{tikzpicture}

%% file: references.bib
@article{quetschlich2023mqt,
  title={{MQT Bench}: Benchmarking software and design automation tools for quantum computing},
  author={Quetschlich, Nils and Burgholzer, Lukas and Wille, Robert},
  journal={Quantum},
  volume={7},
  pages={1062},
  year={2023},
  publisher={Verein zur F{\"o}rderung des Open Access Publizierens in den Quantenwissenschaften}
}

@inproceedings{tomesh2022supermarq,
  title={{SupermarQ}: A scalable quantum benchmark suite},
  author={Tomesh, Teague and Gokhale, Pranav and Omole, Victory and Ravi, Gokul Subramanian and Smith, Kaitlin N and Viszlai, Joshua and Wu, Xin-Chuan and Hardavellas, Nikos and Martonosi, Margaret R and Chong, Frederic T},
  booktitle={2022 IEEE International Symposium on High-Performance Computer Architecture (HPCA)},
  pages={587--603},
  year={2022},
  organization={IEEE}
}

@inproceedings{chatterjee2024magic,
  title={Magic mirror on the wall, how to benchmark quantum error correction codes, overall?},
  author={Chatterjee, Avimita and Ghosh, Swaroop},
  booktitle={2024 IEEE International Conference on Quantum Computing and Engineering (QCE)},
  volume={1},
  pages={356--367},
  year={2024},
  organization={IEEE}
}

@inproceedings{vishwakarma2024qiskit,
  title={{Qiskit HumanEval}: An evaluation benchmark for quantum code generative models},
  author={Vishwakarma, Sanjay and Harkins, Francis and Golecha, Siddharth and Bajpe, Vishal Sharathchandra and Dupuis, Nicolas and Buratti, Luca and Kremer, David and Faro, Ismael and Puri, Ruchir and Cruz-Benito, Juan},
  booktitle={2024 IEEE International Conference on Quantum Computing and Engineering (QCE)},
  volume={1},
  pages={1169--1176},
  year={2024},
  organization={IEEE}
}

@inproceedings{dupuis2024qiskit,
  title={{Qiskit Code Assistant}: Training {LLMs} for generating quantum computing code},
  author={Dupuis, Nicolas and Buratti, Luca and Vishwakarma, Sanjay and Forrat, Aitana Viudes and Kremer, David and Faro, Ismael and Puri, Ruchir and Cruz-Benito, Juan},
  booktitle={2024 IEEE LLM Aided Design Workshop (LAD)},
  pages={1--4},
  year={2024},
  organization={IEEE}
}

@article{basit2025qhackbench,
  title={{QHackBench}: Benchmarking large language models for quantum code generation using {PennyLane} hackathon challenges},
  author={Basit, Abdul and Shao, Minghao and Asif, Muhammad Haider and Innan, Nouhaila and Kashif, Muhammad and Marchisio, Alberto and Shafique, Muhammad},
  journal={arXiv preprint arXiv:2506.20008},
  year={2025}
}

@article{Basitetal_12025,
  author = {Basit, Abdul and Shao, Minghao and Asif, Muhammad Haider and Innan, Nouhaila and Kashif, Muhammad and Marchisio, Alberto and Shafique, Muhammad},
  title = {{PennyCoder}: Efficient Domain-Specific {LLMs} for {PennyLane}-Based Quantum Code Generation},
  journal = {arXiv preprint arXiv:2502.01196},
  year = {2025}
}

@article{yang2024qcircuitnet,
  title={{QCircuitNet}: A Large-Scale Hierarchical Dataset for Quantum Algorithm Design},
  author={Yang, Rui and Gu, Yuntian and Wang, Ziruo and Liang, Yitao and Li, Tongyang},
  journal={arXiv preprint arXiv:2410.07961},
  year={2024}
}

@article{kheiri2025qspark,
  title={{QSpark}: Towards Reliable {Qiskit} Code Generation},
  author={Kheiri, Kiana and Aamir, Aamna and Miranskyy, Andriy and Ding, Chen},
  journal={arXiv preprint arXiv:2507.12642},
  year={2025}
}

@article{dupuis2025quantum,
  title={Quantum Verifiable Rewards for Post-Training {Qiskit Code Assistant}},
  author={Dupuis, Nicolas and Tiwari, Adarsh and Mroueh, Youssef and Kremer, David and Faro, Ismael and Cruz-Benito, Juan},
  journal={arXiv preprint arXiv:2508.20907},
  year={2025}
}

@article{wang2025compilation,
  title={Compilation, Optimization, Error Mitigation, and Machine Learning in Quantum Algorithms},
  author={Wang, Shuangbao Paul and Mao, Jianzhou and Sakk, Eric},
  journal={arXiv preprint arXiv:2506.15760},
  year={2025}
}

@article{basit2025pennylang,
  title={{PennyLang}: Pioneering {LLM}-based quantum code generation with a novel {PennyLane}-centric dataset},
  author={Basit, Abdul and Innan, Nouhaila and Asif, Muhammad Haider and Shao, Minghao and Kashif, Muhammad and Marchisio, Alberto and Shafique, Muhammad},
  journal={arXiv preprint arXiv:2503.02497},
  year={2025}
}

@inproceedings{aragones2024c4q,
  title={{C4Q}: A Chatbot for Quantum},
  author={Aragon{\'e}s-Soria, Yaiza and Oriol, Manuel},
  booktitle={Proceedings of the 5th ACM/IEEE International Workshop on Quantum Software Engineering},
  pages={29--36},
  year={2024}
}

@inproceedings{apak2024ketgpt,
  title={{KetGPT}: Dataset augmentation of quantum circuits using transformers},
  author={Apak, Boran and Bandic, Medina and Sarkar, Aritra and Feld, Sebastian},
  booktitle={International Conference on Computational Science},
  pages={235--251},
  year={2024},
  organization={Springer}
}

@inproceedings{mao2025towards,
  title={Towards Defect Prediction for Quantum Software},
  author={Mao, Xuan and Huang, Zijie and Ge, Jianxin and Wang, Chao and Wang, Wuxu and Cai, Lizhi},
  booktitle={2025 IEEE/ACM International Workshop on Quantum Software Engineering (Q-SE)},
  pages={1--8},
  year={2025},
  organization={IEEE}
}

@inproceedings{jern2025agent,
  title={{Agent-Q}: Fine-Tuning Large Language Models for Quantum Circuit Generation and Optimization},
  author={Jern, Linus and Uotila, Valter and Yu, Cong and Zhao, Bo},
  booktitle={2025 IEEE International Conference on Quantum Computing and Engineering (QCE)},
  year={2025}
}

@inproceedings{mikuriya2025qcoder,
  title={{QCoder} Benchmark: Bridging Language Generation and Quantum Hardware through Simulator-Based Feedback},
  author={Mikuriya, Taku and Ishigaki, Tatsuya and Kawarada, Masayuki and Minami, Shunya and Kadowaki, Tadashi and Suzuki, Yohichi and Naito, Soshun and Takada, Shunya and Kato, Takumi and Basseda, Tamotsu and others},
  booktitle={Proceedings of the 18th International Natural Language Generation Conference},
  pages={743--752},
  year={2025}
}

@misc{chen2021evaluatingHumaneval,
      title={Evaluating Large Language Models Trained on Code},
      author={Mark Chen and Jerry Tworek and Heewoo Jun and Qiming Yuan and Henrique Ponde de Oliveira Pinto and Jared Kaplan and Harri Edwards and Yuri Burda and Nicholas Joseph and Greg Brockman and Alex Ray and Raul Puri and Gretchen Krueger and Michael Petrov and Heidy Khlaaf and Girish Sastry and Pamela Mishkin and Brooke Chan and Scott Gray and Nick Ryder and Mikhail Pavlov and Alethea Power and Lukasz Kaiser and Mohammad Bavarian and Clemens Winter and Philippe Tillet and Felipe Petroski Such and Dave Cummings and Matthias Plappert and Fotios Chantzis and Elizabeth Barnes and Ariel Herbert-Voss and William Hebgen Guss and Alex Nichol and Alex Paino and Nikolas Tezak and Jie Tang and Igor Babuschkin and Suchir Balaji and Shantanu Jain and William Saunders and Christopher Hesse and Andrew N. Carr and Jan Leike and Josh Achiam and Vedant Misra and Evan Morikawa and Alec Radford and Matthew Knight and Miles Brundage and Mira Murati and Katie Mayer and Peter Welinder and Bob McGrew and Dario Amodei and Sam McCandlish and Ilya Sutskever and Wojciech Zaremba},
      year={2021},
      eprint={2107.03374},
      archivePrefix={arXiv},
      primaryClass={cs.LG}
}

@article{gidney2021stim,
  title={{Stim}: a fast stabilizer circuit simulator},
  author={Gidney, Craig},
  journal={Quantum},
  volume={5},
  pages={497},
  year={2021},
  publisher={Verein zur F{\"o}rderung des Open Access Publizierens in den Quantenwissenschaften}
}

@article{higgott2025sparse,
  title={Sparse blossom: correcting a million errors per core second with minimum-weight matching},
  author={Higgott, Oscar and Gidney, Craig},
  journal={Quantum},
  volume={9},
  pages={1600},
  year={2025},
  publisher={Verein zur F{\"o}rderung des Open Access Publizierens in den Quantenwissenschaften}
}

@article{bausch2024alphaqubit,
  title={Learning high-accuracy error decoding for quantum processors},
  author={Bausch, Johannes and Senior, Andrew W and Heras, Francisco J H and Edlich, Thomas and Davies, Alex and Newman, Michael and Jones, Cody and Satzinger, Kevin and Niu, Murphy Yuezhen and others},
  journal={Nature},
  volume={635},
  pages={834--840},
  year={2024},
  publisher={Nature Publishing Group}
}

@article{lewis2020retrieval,
  title={Retrieval-augmented generation for knowledge-intensive {NLP} tasks},
  author={Lewis, Patrick and Perez, Ethan and Piktus, Aleksandra and Petroni, Fabio and Karpukhin, Vladimir and Goyal, Naman and K{\"u}ttler, Heinrich and Lewis, Mike and Yih, Wen-tau and Rockt{\"a}schel, Tim and others},
  journal={Advances in Neural Information Processing Systems},
  volume={33},
  pages={9459--9474},
  year={2020}
}

@article{aicqc2025nature,
  title={Artificial intelligence for quantum computing},
  author={Alexeev, Yuri and Farag, Marwa H. and Patti, Taylor L. and Wolf, Mark E. and Ares, Natalia and Aspuru-Guzik, Al{\'a}n and Benjamin, Simon C. and Melko, Roger G. and Nakaji, Kouhei and Peruzzo, Alberto and Rao, Pooja and Schmitt, Bruno and Stanwyck, Sam and Tubman, Norm M. and Wang, Hanrui and Costa, Timothy},
  journal={Nature Communications},
  volume={16},
  pages={10829},
  doi={10.1038/s41467-025-65836-3},
  year={2025},
  publisher={Nature Publishing Group}
}

@misc{crewai2024,
  title={{CrewAI}: Framework for orchestrating role-playing autonomous {AI} agents},
  author={Moura, Jo{\~a}o},
  year={2024},
  howpublished={\url{https://github.com/crewAIInc/crewAI}}
}

@inproceedings{reimers2019sentence,
  title={Sentence-{BERT}: Sentence embeddings using {S}iamese {BERT}-networks},
  author={Reimers, Nils and Gurevych, Iryna},
  booktitle={Proceedings of the 2019 Conference on Empirical Methods in Natural Language Processing},
  pages={3982--3992},
  year={2019}
}

@article{quasar2025,
  title={{QUASAR}: Quantum Assembly Code Generation Using Tool-Augmented {LLMs} via Agentic {RL}},
  author={Yu, Cong and Uotila, Valter and Deng, Shilong and Wu, Qingyuan and Shi, Tuo and Jiang, Songlin and You, Lei and Zhao, Bo},
  journal={arXiv preprint arXiv:2510.00967},
  year={2025}
}

@article{fowler2012surface,
  title={Surface codes: Towards practical large-scale quantum computation},
  author={Fowler, Austin G. and Mariantoni, Matteo and Martinis, John M. and Cleland, Andrew N.},
  journal={Physical Review A},
  volume={86},
  number={3},
  pages={032324},
  year={2012},
  publisher={American Physical Society}
}

@article{acharya2024surfaceqec,
  title={Quantum error correction below the surface code threshold},
  author={Acharya, Rajeev and {Google Quantum AI}},
  journal={Nature},
  volume={638},
  pages={920--926},
  year={2025}
}

@inproceedings{shinn2023reflexion,
  title={Reflexion: Language Agents with Verbal Reinforcement Learning},
  author={Shinn, Noah and Cassano, Federico and Gopinath, Ashwin and Narasimhan, Karthik and Yao, Shunyu},
  booktitle={Advances in Neural Information Processing Systems},
  volume={36},
  year={2023}
}
